\documentclass[pdflatex,sn-mathphys-ay]{sn-jnl}

\usepackage{graphicx}
\usepackage{lmodern}
\usepackage{amsmath,amssymb,amsfonts}
\usepackage{booktabs}
\usepackage{listings}

\lstdefinestyle{Rcode}{
  language=R,
  basicstyle=\ttfamily\small,
  breaklines=true,
  frame=single,
  columns=fullflexible,
  showstringspaces=false}

\lstnewenvironment{Code}{\lstset{style=Rcode}}{}

\usepackage{url}

\providecommand{\pkg}[1]{\texttt{#1}}

\providecommand{\code}[1]{\texttt{#1}}

\begin{document}

\title{Data Consistency and Minimal Change in Rule-Based Editing:
  A Comparative Study}

\author*[1]{\fnm{Pierpaolo} \sur{Massoli}}

\email{pimassol@istat.it}

\affil[1]{
\orgdiv{Directorate for Methodology and Statistical Process
Design (DCME)},
\orgname{Italian National Institute of Statistics (ISTAT)},
\orgaddress{\street{Via Cesare Balbo 16},\city{Rome},
\postcode{00184},\country{Italy}}}


\abstract{
Statistical data editing aims to ensure that recorded values satisfy
structural as well as logical requirements while limiting changes to
the observed data. These objectives motivate a comparative assessment
of procedures that differ in how they identify errors and construct
corrections. This article compares two different approaches within a
common rule-based editing framework. One approach combines graph-based
representations of structural dependencies and logical edits with
stochastic correction guided by valid donor records. The other
implements automatic editing and imputation based on the Fellegi--Holt
framework. The study examines their methodological foundations and
establishes a common specification of variable domains, consistency
rules, and input data. A synthetic questionnaire case study provides
the setting for evaluating both procedures under shared validation
criteria. The comparison considers consistency restoration, the number
of modified values, computational time, and unresolved records.
Particular attention is devoted to distinguishing the search for
admissible corrections from the pursuit of minimum change, including
the conditions required for meaningful comparisons between these
objectives. Independently verified outputs and documented data and
metadata transformations support reproducibility. The article
discusses the methodological and practical implications of the
comparison for questionnaire data and other structured statistical
applications. }


\maketitle


\section{Introduction}
\label{sec:intro}

Statistical data editing assesses whether recorded observations
satisfy requirements established through subject-matter knowledge and
identifies inconsistencies requiring correction. In official
statistics, these requirements concern variable domains, relationships
between values, and structural dependencies governing the
applicability of individual fields. Editing requires a coherent
specification of admissible data and a procedure for restoring
compliance with that specification \citep{FellegiHolt1976,deWaal2011}.
\par
The Fellegi--Holt framework connects consistency restoration with the
minimum-change principle. Error localization seeks a smallest, or
least costly, set of fields whose replacement permits a record to
satisfy all edits. Consistent imputation then supplies replacement
values. The distinction matters because selecting fields and
constructing an admissible completed record are related but separate
tasks. Moreover, minimum change is defined relative to specified
domains, constraints, and modification costs; it does not by itself
establish that corrected values reproduce the unknown true
observations \citep{FellegiHolt1976}.
\par
SCIA, the Sistema Controllo ed Imputazione Automatici, implements
categorical editing within this framework. Its methodological and
operational foundations encompass
domain specification, incompatibility rules, implicit-edit derivation,
error localization, and imputation \citep{Istat2004}. This provides
the reference approach for the comparison developed here. 
An earlier empirical comparison examined SCIA alongside an R-based
workflow for data validation, error localization, and imputation,
using data from the 2020 Italian Agricultural Census
\citep{BuglielliEtAl2022}.
\par
Structural dependencies introduce a practical difficulty. In
questionnaires, an answer may determine whether subsequent questions
must be answered or skipped. Similar dependencies occur in statistical
and administrative registers, where an entity classification or
activity determines which attributes apply. A blank can therefore
represent either a legitimate absence or a missing required response.
Changing an upstream value may remove one violation while creating
another, so corrections must be checked against the complete
specification.
\par
This article compares SCIA with \pkg{SSPICE}, the Systematic
Skip-Pattern Integrity and Consistency Engine \citep{SSPICE}. The
comparison concerns their treatment of a common editing problem, with
particular attention to consistency restoration and the number of
changes introduced into the input data. The purpose is to examine how
different correction strategies address these objectives under shared
data and validation requirements.
\par
\pkg{SSPICE} represents structural dependencies through a directed
acyclic graph and incorporates auxiliary variables and logical edits
to express additional consistency conditions. The routing
representation induces a Horn theory whose requirements contribute to
record-level diagnostics. A violation Hamiltonian guides local
stochastic correction, with simulated-annealing acceptance and
replacement distributions estimated from a fixed pool of valid donor
records. Earlier work on graph-based questionnaire modelling and the
generation of incompatibility rules provides relevant methodological
background \citep{Massoli2008,LoCastroMassoli2021}. The theoretical
elements are recalled to explain the procedure and its comparison with
SCIA; a comprehensive formal treatment is beyond the article's scope.
\par
The comparison therefore brings together a graph-based stochastic
procedure and a procedure developed within the classical automatic
editing framework. Subsequent extensions of the latter allow
correction operations involving several fields and formulate their
selection as a mixed-integer programming problem
\citep{Scholtus2016,DaalmansScholtus2018}. These developments provide
methodological context, while the empirical comparator in this article
remains SCIA as configured for the study.
\par
A meaningful comparison requires more than running both programs on
the same input data. Their representations of domains, missing values,
structural dependencies, and logical requirements must describe the
same admissible records. Accordingly, the study documents the
translation of the common metadata into the representations required
by each procedure. Corrected outputs are evaluated independently
against the shared specification, together with the internal
diagnostic information.
\par
The empirical investigation uses synthetic questionnaire data based on
Flash Eurobarometer 525 \citep{FL525Questionnaire}. It examines the
ability to produce admissible records, the number of modified values,
computational time, and unresolved cases. Consistency restoration is
assessed over the full set of initially inconsistent records, whereas
modification counts are also compared on records successfully
corrected by both procedures. This separates correction coverage from
the amount of intervention on comparable successful outputs.
\par
Section~\ref{sec:methods} introduces the methodological foundations of
\pkg{SSPICE} and SCIA in separate subsections. Section~3 describes the
case study, the synthetic data, and the common metadata specification.
Section~4 presents the comparison with respect to consistency
restoration and minimum change. Section~5 discusses the methodological
and practical implications, and Section~6 concludes the article.


\section{Theoretical background}
\label{sec:methods}

Both approaches assess records against prescribed domains and
consistency requirements, but use different strategies to construct
corrections. Let $x=(x_1,\ldots,x_p)$ denote an observed record and
let $y$ denote a candidate correction. Write $\mathcal{Y}(x)$ for the
candidate space respecting variable domains and editability
restrictions, including any immutable fields. The admissible subset is
\begin{equation}
\mathcal{F}(x)=\{y\in\mathcal{Y}(x):
                 y\text{ satisfies all prescribed requirements}\}.
\label{eq:feasible-set}
\end{equation}
Structural blanks are represented explicitly and distinguished from
numerical zero. Derived variables are evaluated from the candidate's
underlying values and must satisfy their definitions. These
conventions are essential for comparing procedures that encode the
same requirements in different forms.
\par
Consistency restoration seeks a member of $\mathcal{F}(x)$. Minimum
change additionally ranks admissible candidates by their distance from
the observed record. For a declared set $J$ of charged original
fields, a common comparison criterion is
\begin{equation}
C(y\mid x)=\sum_{j\in J}w_j\,\mathbf{1}\{y_j\ne x_j\},
\qquad w_j>0,
\label{eq:change-cost}
\end{equation}
where $\mathbf{1}\{\cdot\}$ is the indicator function. Equal weights
count modified fields. Filling a blank, blanking a recorded value, and
replacing one recorded value by another each count as a modification
under this criterion. Deterministically recomputed fields are excluded
unless explicitly included in the accounting convention. Costs refer
to the final correction relative to $x$, rather than the number of
moves made during search. The internal criteria of the two procedures
need not coincide with Equation~\ref{eq:change-cost}.

\subsection{Graph-based stochastic editing with SSPICE}
\label{sec:sspice-theory}

\pkg{SSPICE} links structural metadata, consistency checks,
diagnostics, and correction through a common representation
\citep{SSPICE}. Its graph-based formulation builds on questionnaire
modelling and the translation of questionnaire metadata into editing
requirements \citep{Massoli2008,LoCastroMassoli2021}. Questionnaire
routing provides the principal example, but the same representation
can describe other field dependencies admitting the required acyclic
structure. After normalization, the structural specification is
represented by a directed acyclic graph $G=(V,E)$ with a designated
starting variable and a terminal state. Nodes represent variables or
contracted logical groups. Each permitted category of an active
variable selects a successor and identifies fields required to remain
blank. Distinct categories can select the same successor while
retaining separate modal identifiers. The graph therefore records more
information than ordinary adjacency: response categories determine
which transition is active.
\par
Normalization makes compound conditions explicit. An OR group can
represent the presence of at least one populated constituent, whereas
an XOR group identifies the selected alternative under an exclusivity
requirement. Auxiliary variables express decisions depending on
several inputs. Their values must remain consistent with those inputs,
and externally supplied information retains its declared restrictions.
\par
For variable $V_i$ and category $a$, let $\tau(i,a)$ be the selected
successor and $S(i,a)$ the set of fields required to be inactive.
Write $P_j$ for the proposition that field $j$ contains a permitted
value. A nonterminal transition generates the requirements
\begin{equation}
(V_i=a)\Longrightarrow P_{\tau(i,a)},
\qquad
(V_i=a)\land P_k\Longrightarrow\bot,
\quad k\in S(i,a).
\label{eq:routing-horn}
\end{equation}
The first implication requires the selected successor to be filled;
the second forbids a populated skipped field. Here $\bot$ denotes
falsity. Terminal transitions generate only their applicable skip
requirements. Both forms are Horn clauses: each clause contains at
most one positive literal. The indexed representation retains the link
between a requirement and its originating metadata.
\par
These implications must be interpreted together with record-domain
conditions. In particular, the starting variable must be active and
populated noninitial fields must have the prescribed predecessor
support. Otherwise, an entirely blank record could satisfy the
implications vacuously. Under the normalized deterministic routing
specification, these conditions and the generated requirements
characterize admissible modal paths. This characterization concerns
the declared representation, including its treatment of interruption
and termination.
\par
Logical and arithmetic edits impose additional conditions that need
not follow from routing. Their outcomes are computed from the current
candidate and checked against accepted outcomes. An outcome indicating
that an edit is inactive or cannot be evaluated must be distinguished
from a satisfied substantive relationship. Missing inputs required by
routing remain violations even if a separate semantic comparison is
unevaluable. Edit outcomes cannot be independently assigned acceptable
values to bypass their defining predicates.
\par
Validation evaluates the supplied requirements on a complete
candidate; it does not require materializing their full deductive
closure. A model of a theory already satisfies its logical
consequences. Horn inference also admits algorithms linear in the size
of the propositional input, but this property does not imply that
finding a minimum-change correction is a linear-time problem.
Evaluating arithmetic predicates and constructing replacements remain
separate computational tasks.
\par
Diagnostics identify failed requirements and editable inputs capable
of affecting them. If a failure concerns a derived quantity, these
inputs include its underlying fields. Modifying an activating answer
may repair a conflict by changing applicability, while also creating
requirements elsewhere. Candidate evaluation must therefore account
for induced routing changes and recompute affected auxiliary and edit
values.
\par
Let $N_R(y)$, $N_L(y)$, and $N_A(y)$ count routing, logical-edit, and
auxiliary-consistency violations. The violation Hamiltonian is
\begin{equation}
H(y)=\alpha_R N_R(y)+\alpha_L N_L(y)+\alpha_A N_A(y),
\qquad \alpha_R,\alpha_L,\alpha_A>0.
\label{eq:violation-energy}
\end{equation}
Provided the checks cover every requirement and the candidate-domain
conditions are enforced or checked, $H(y)=0$ is equivalent to
$y\in\mathcal{F}(x)$. Positive weights change the ranking of
inconsistent candidates without changing this zero set. Thus a
verified zero-energy record establishes admissibility, independently
of how it was found. It does not establish minimum modification cost.
\par
The correction engine explores local replacements using a fixed pool
of initially admissible records. For a response field requiring a
value, it constructs an empirical distribution of categories from
that pool, conditional on preceding-variable information and, when
specified, strata. If conditional support is insufficient, it uses
less restrictive conditioning, down to a marginal donor distribution
when the configured fallback permits it. Values are sampled from
these empirical distributions to construct local proposals. Different
fields and successive proposals can therefore draw on different
contributions from the pool; the procedure does not select one donor
and copy its joint response vector into the recipient as a classical
joint hot-deck operation would do. Here donor-based refers to the
estimation of proposal distributions from admissible records.
\par
A proposed fill is evaluated within the current recipient record,
with affected routing states, auxiliary values, and logical edits
recomputed. Proposal generation and acceptance are separate steps:
a sampled category is not automatically retained, and its empirical
support does not guarantee an admissible completed record. The search
can also blank or replace existing responses when required by the
changing path. A blank is filled only when the corresponding field
must be populated under the candidate routing; structural blanks are
part of the admissibility specification. Corrected records are not
added to the fixed pool. In this application no strata are specified,
so conditioning and fallback concern preceding-variable information
and the available donor support.
\par
The internal score combines violation penalties with a directional
change distance,
\begin{equation}
E(y\mid x)=H(y)+\lambda D(y,x),
\qquad
D(y,x)=p_f N_f+p_b N_b+p_c N_c,
\label{eq:sspice-score}
\end{equation}
where $N_f$, $N_b$, and $N_c$ count fills, blanks, and replacements of
present values relative to the original record. The penalties need not
be equal, so $D$ need not coincide with the common change count in
Equation~\ref{eq:change-cost}.
\par
In the documented engine, a decrease in the total violation count is
accepted directly. Other proposals undergo simulated-annealing
acceptance based on the score difference, temperature, and an
additional penalty for increasing violations. The best state is
retained by prioritizing violation count and then change distance.
Cooling, local proposal support, and a finite iteration budget define
a practical stochastic search. Stopping at an admissible record does
not exhaust other admissible corrections or certify global minimum
cost. Likewise, failure to find an admissible record does not prove
that $\mathcal{F}(x)$ is empty.
\subsection{Fellegi--Holt editing and its implementation in SCIA}
\label{sec:scia-theory}

The Fellegi--Holt framework formalizes automatic editing through a
common set of requirements governing both error localization and
consistent imputation. Its central principle is to retain as much
observed information as possible by selecting a smallest set of fields
whose replacement permits the record to satisfy all edits. Confidence
weights generalize this principle by assigning higher intervention
costs to fields regarded as more reliable
\citep{FellegiHolt1976,deWaal2011}. With the admissible set and cost
defined above, the target is
\begin{equation}
C^\star(x)=\min_{y\in\mathcal{F}(x)}C(y\mid x),
\qquad \mathcal{F}(x)\ne\varnothing.
\label{eq:minimum-change}
\end{equation}
Error localization determines which fields can be replaced while the
remaining observations are retained. Consistent imputation supplies
values for those fields under the joint requirements. An optimal field
selection need not determine a unique corrected record. Its optimality
also concerns the declared modification criterion, rather than the
accuracy of replacement values or the preservation of every
statistical relationship \citep{FellegiHolt1976,deWaal2011}.
\par
SCIA implements the categorical version of this framework. Domains
identify permitted categories, including an explicit
code for structural blanks where required. The edit specification
identifies combinations that cannot occur in an admissible record.
Checking domains, defining incompatibilities, deriving implicit edits,
localizing errors, and imputing replacements are connected stages of
the same processing scheme \citep{Istat2004}.
\par
For categorical fields with domains $D_1,\ldots,D_p$, a normal-form
incompatibility is a Cartesian product of domain subsets,
\begin{equation}
B_r=A_{r1}\times\cdots\times A_{rp},
\qquad A_{rj}\subseteq D_j.
\label{eq:normal-form-edit}
\end{equation}
A record violates edit $r$ when its values jointly belong to $B_r$. A
field enters the edit when its subset is a proper restriction of its
domain; a full-domain factor imposes no restriction. Within a field,
several listed categories are alternatives, while the restrictions on
different fields must hold simultaneously for the incompatibility to
be activated. More general categorical incompatibilities can be
expressed as unions of normal-form edits
\citep{FellegiHolt1976,Istat2004}.
\par
This representation connects SCIA to the compatibility requirements
used by \pkg{SSPICE}. An implication is violated precisely when its
antecedent is true and its consequent is false. For example, requiring
a field to be populated after a particular answer is equivalent to
forbidding that answer together with a blank in the required field.
Conversely, skipping a field requires forbidding the activating answer
together with a populated value in that field. Such translations
preserve admissibility only if category domains, missing-value
conventions, and relationships defining derived variables are
preserved as well.
\par
The classical framework distinguishes explicit edits, specified by the
methodologist, from implicit edits, derived from them. Explicit edits
suffice to classify complete records as consistent or inconsistent.
Implicit edits add no new substantive requirement, but expose
completion restrictions that are needed by the classical
error-localization procedure \citep{FellegiHolt1976,Istat2004}.
\par
For example, consider binary variables with requirements $A\leq B$ and
$B\leq C$, and record $(A,B,C)=(1,0,0)$. Only the first requirement
initially fails. Selecting $B$ alone covers this failure, but
replacing its value by one activates the second incompatibility. The
implicit requirement $A\leq C$ shows that changing $B$ alone cannot
produce a consistent completion. Changing $A$ to zero restores
consistency with one modification; retaining $A=1$ requires changing
both other fields. Thus covering currently failed explicit edits need
not identify a set of fields sufficient for correction.
\par
SCIA derives implicit edits through iterative elimination of a
generating variable. Combinations of edits whose restrictions cover
its entire domain yield an implied incompatibility on the remaining
fields, provided their remaining restrictions have a nonempty joint
intersection. Essentially new edits are incorporated into the current
set, and generation is repeated until no further edits are produced
\citep{FellegiHolt1976,Istat2004,Greenberg1986}. During derivation,
SCIA groups edits into equivalence classes for the generating variable
and prunes redundant combinations during the search. This is a
domain-covering and variable-elimination procedure; it differs from
selecting fields to modify in an individual record.
\par
Let $\mathcal{R}(x)$ index the edits activated by $x$ in a suitable
complete representation, and let $I_r$ be the fields entering edit
$r$. With $z_j=1$ indicating selection of editable field $j$ for
replacement, weighted localization has the covering formulation
\begin{equation}
\begin{aligned}
\min_z\quad &\sum_{j\in J}w_jz_j,\\
\text{subject to}\quad
 &\sum_{j\in I_r\cap J}z_j\geq 1,
       \quad r\in\mathcal{R}(x),\\
 &z_j\in\{0,1\},\quad j\in J.
\end{aligned}
\label{eq:covering-localization}
\end{equation}
Equation~\ref{eq:covering-localization} is a weighted set-covering
problem: violated edits are the elements to be covered, and each
editable field covers the violated edits in which it participates.
Under the classical completeness and domain assumptions, a cover
identifies fields admitting a consistent completion while preserving
the unselected coordinates. Fixed fields are excluded from selection;
their retained values can prevent completion
\citep{FellegiHolt1976,Greenberg1986}. The minimum weighted
fields-to-impute problem for categorical data and general edits is
NP-hard \citep{GarfinkelEtAl1986}.
\par
SCIA's localization strategy must be distinguished from the exact
optimization target. The strategy considered here constructs a greedy
cover by repeatedly selecting a field covering the largest number of
uncovered violated edits. Fixity levels restrict the eligible fields,
and ties are resolved randomly. This is the unit-cost form of the
classical greedy set-covering strategy \citep{Chvatal1979}; it does not
in general guarantee a minimum-cost cover. An enumerative refinement
can seek a smaller cover, but is inactive in the examined version.
Consequently, the Fellegi--Holt optimum remains the mathematical
target; its attainment depends on the localization search actually
performed. Completing implicit-edit derivation does not by itself
certify that the selected cover is optimal.
\par
Complete-edit derivation can be computationally demanding because its
size depends on domain structure and interactions among rules. This is
a property of the classical computational strategy, not a requirement
for validating a complete record. It also does not imply that every
exact minimum-change algorithm must materialize all implicit edits.
The comparison concerns the derivation and correction workflow
implemented in SCIA, rather than every possible algorithm for the
Fellegi--Holt objective.
\par
SCIA permits additional control through variable fixity, matching
conditions, and donor strata. Fixity levels express relative
priorities in selecting fields, while the highest documented level
prevents modification. These priorities should not automatically be
interpreted as ordinary numerical weights in
Equation~\ref{eq:covering-localization}. Their settings determine
which interventions are permitted or preferred, and must be considered
when comparing observed changes with a common retrospective cost
\citep{Istat2004}.
\par
Once fields have been selected, their replacement values must satisfy
all applicable edits together with the retained observations. The
SCIA methodology describes joint and sequential hot-deck
imputation. In joint imputation, the selected fields receive their
values together from a compatible donor, while the unselected
recipient fields are retained. The donor contribution must satisfy
the edits in combination with those retained fields. In sequential
imputation, fields are filled successively within their current
admissible value sets, taking earlier imputations into account.
Required missing responses are treated within this localization and
consistent-completion scheme; structural blanks remain permitted
where the routing specification requires them. The documented SCIA procedure first attempts joint donor
imputation with restricted matching, then relaxes matching where
permitted, and can resort to sequential imputation within admissible
value sets. Fallback sampling among permitted values is also described
\citep{Istat2004}.
\par
A valid donor does not make an arbitrary mixture of donor and
recipient values consistent. The donor contribution must be compatible
with the retained values and with other replacements. Theoretical
completability under the domains must therefore be distinguished from
the availability of a suitable donor under the configured matching
restrictions. Sequential imputation likewise requires reassessing the
admissible values as earlier replacements are fixed. These properties
explain why localization and imputation are distinct stages while
remaining coupled through the same edit specification
\citep{FellegiHolt1976,Istat2004}.
\par
A subsequent extension generalizes minimum change from fields to
allowed correction operations. Interchanging two recorded values, for
example, may represent one underlying error while modifying two cells.
Mixed-integer programming provides a way to select such operations and
their parameters under consistency constraints
\citep{Scholtus2016,DaalmansScholtus2018}. This improvement concerns
the intervention criterion and its computational treatment; it is not
an additional capability assumed for SCIA in this study. The
comparator remains the categorical localization and imputation
procedure described above.
\par
If correction is performed by blocks, the complete dependency
structure must still be respected. Independent blocks with additive
costs can be optimized separately. When blocks share boundary
variables, retaining earlier decisions may exclude a cheaper
correction of the complete record. Acyclic routing alone does not
establish independence because semantic edits and auxiliary
definitions may connect blocks. A hierarchical configuration therefore
requires final verification against the common full-record
specification and a separate assessment of any claim of global minimum
change.
\par


\section{Case study: Flash Eurobarometer 525}
\label{sec:case-study}

\subsection{Questionnaire and scope}
\label{sec:case-questionnaire}

The case study is based on Flash Eurobarometer 525, \emph{Monitoring
the level of financial literacy in the EU}, March--April 2023, using
the basic bilingual questionnaire identified by GESIS study number
ZA7985 \citep{FL525Questionnaire}. The questionnaire supplies the
substantive structure from which the editing metadata were derived.
This application illustrates the general framework on survey data; the
framework also accommodates statistical and administrative register
records whose dependencies can be expressed through the same
structural metadata and edit definitions. The observations used in the
experiment are 30,000 synthetic records, rather than respondent
microdata from the Eurobarometer survey. The instrument combines
demographic and eligibility questions with questions on financial
knowledge, attitudes, financial products, income, employment, and
household characteristics. It includes conditional questions, early
interview termination, multiple-response items, and special response
codes. These features require distinguishing an unselected option, a
structurally skipped response, and an omitted required answer. The
application translates these instructions into explicit routing,
domains, auxiliary definitions, and logical edits. Numerical bounds,
local-code representations, and compound-response encodings are
operational choices documented in the metadata. The experiment
evaluates consistency relative to that implemented specification. It
does not evaluate financial literacy in the EU or reproduce the
survey's population distributions.

\subsection{Record representation and metadata}
\label{sec:case-metadata}

The original data table has 73 columns: 71 response fields, the unique
key \code{ID\_RECORD}, and the technical marker \code{END\_INTERVIEW}.
Multiple-response questions occupy separate binary columns. When such
a question is administered, 1 denotes selection and 0 denotes
nonselection; a blank denotes absence of a recorded value. Three
auxiliary variables are derived at runtime: \code{VAUX\_AGE},
\code{VAUX\_D3B}, and \code{VAUX\_NAT}. Five logical-edit variables
are also derived to encode nationality conditions, permitted binary
values, education codes, and other logical consistency requirements.
None is
stored as an original response column or charged as a response
modification.
\begin{table}[htbp]
\centering\small
\begin{tabular}{p{0.38\linewidth}p{0.54\linewidth}}
\toprule
Metadata & Role in the application\\
\midrule
Routing specification & Variable order, structural domains, groups,
and jumps; 76 rows before adding logical edits.\\
Auxiliary definitions & Definitions of the three auxiliary variables;
89 metadata rows.\\
Logical-edit definitions & Definitions of the five logical-edit
variables; 288 metadata rows.\\
Category mapping & 90 observed-to-structural category
correspondences for 15 variables.\\
Variable dictionary & Names, roles, meanings, and observed
domains of the original and auxiliary fields.\\
\bottomrule
\end{tabular}
\caption{FL525 metadata.}
\label{tab:fl525-metadata}
\end{table}
The base routing table contains the 73 original fields and three
auxiliary nodes. Adding five logical-edit nodes gives the 81-node
representation used by the correction run. All routing group
identifiers are zero: multiple-response constraints are expressed
through their component fields and logical edits, without OR or XOR
contraction. The fields \code{D12} and \code{DX4} use local codes.
Their internal editing representation distinguishes presence from
absence, while the corrected data retain the original code format.
If a correction introduces a previously missing local code, an
observed code is sampled from the initially valid donors.
Consequently, structural consistency does not determine the
substantive correctness of that newly supplied code.

\subsection{Routing and auxiliary-variable examples}
\label{sec:case-routing}

Age provides a direct connection between the questionnaire and its
metadata. The questionnaire terminates the interview when age is below
15. The auxiliary definition assigns category 1 to ages
15--120 and category 2 to ages 0--14:
\begin{lstlisting}[basicstyle=\ttfamily\small,frame=single]
VAUX_AGE;1;D1;;;;15;120;NULL
VAUX_AGE;2;D1;;;;0;14;NULL
\end{lstlisting}
The corresponding routing rows make category 2 jump to the technical
end marker:
\begin{lstlisting}[basicstyle=\ttfamily\small,frame=single]
D1;1;0;120;0;0
VAUX_AGE;2;1;2;0;1;2;END_INTERVIEW
\end{lstlisting}
Trailing empty columns are omitted from this excerpt. The age
threshold comes from the questionnaire; the upper bound of 120 is the
implemented domain choice. A changed age requires recomputing
\code{VAUX\_AGE} before assessing the resulting path. Nationality and
residency introduce further dependencies. \code{VAUX\_D3B} determines
whether the detailed nationality block is reached from the recorded
nationality indicators. \code{VAUX\_NAT} summarizes the subsequent
nationality conditions and directs the record either to \code{D12}, to
the residency question, or to interview termination. These definitions
turn conditions involving several response columns into routing
states. Employment supplies a second compact example. The main status
variable \code{D5A} selects the relevant follow-up; completed
follow-ups then rejoin at \code{D13}:
\begin{lstlisting}[basicstyle=\ttfamily\small,frame=single]
D5A;5;1;5;0;4;2;D5C;3;D5D;4;D5E;5;D13
D5B;6;1;6;0;98;;D13
D5C;8;1;8;0;98;;D13
D5D;5;1;5;0;98;;D13
D5E;6;1;6;0;0
\end{lstlisting}
The first \code{D5A} category follows ordinary continuation to
\code{D5B}; the remaining categories use explicit jumps. The metadata
therefore describe both the fields that must be present on a selected
branch and those that must remain blank. The routing DAG comprises 76
nodes and 218 modal arcs. The exact number of routing-compatible
modal paths is
$21\,673\,749\,168\,951\,477\,019\,869\,233$, approximately $2.17
\times 10^{25}$. This count distinguishes response modalities even
when they follow the same sequence of questions and quantifies the
combinatorial size of the routing space underlying the correction
problem.

\subsection{Logical edits and observed category codes}
\label{sec:case-edits}

The five logical-edit variables complement routing. \code{LEDIT\_D3A}
and \code{LEDIT\_D3B} encode conditions on the nationality blocks.
\code{LEDIT\_BINARY} checks the allowed binary values while
accommodating missingness. \code{LEDIT\_D4} accepts the implemented
numerical range or the special codes for education status,
nonresponse, and refusal. All logical-edit outcomes are recomputed
from the base responses and evaluated together with the routing
requirements. Both correction procedures use the combined
specification.
\par
Observed special codes remain distinct from blanks. For example, the
mapping for \code{Q1} assigns structural category 6 to the observed
code 998, meaning ``Don't know.'' A recorded 998 is therefore a
response category, whereas an empty cell is missing. Both methods use
the same observed-code and blank conventions.

\subsection{Synthetic data and controlled alterations}
\label{sec:case-data}

The synthetic records were generated from the questionnaire metadata,
including variable domains, routing, and logical-edit definitions.
The pre-alteration reference is retained to identify the changes
introduced into the editing input.
Direct comparison of input and reference
identifies 67,064 altered response cells across 10,500 records, or
35\% of the dataset. Every observed alteration replaces a nonblank
reference value with a blank input value. The alterations affect 35 of
the 71 response fields, with between 1 and 30 changed responses per
selected record. The largest observed alteration count is therefore
below half of the 71 response fields. The remaining 19,500 records are
unchanged relative to the reference. These counts describe the
controlled alterations; initial admissibility is assessed separately
against the definitive common specification of domains, routing, and
logical edits. Table~\ref{tab:alteration-counts} reports the complete
alteration distribution.
\begin{table}[htbp]
\centering\small
\begin{tabular}{rrr}
\toprule
Altered responses per record & Records & Altered cells\\
\midrule
0 & 19,500 & 0\\
1 & 2,105 & 2,105\\
2 & 2,168 & 4,336\\
3 & 1,911 & 5,733\\
5 & 1,444 & 7,220\\
10 & 1,024 & 10,240\\
15 & 738 & 11,070\\
20 & 477 & 9,540\\
25 & 434 & 10,850\\
30 & 199 & 5,970\\
\addlinespace
Total & 30,000 & 67,064\\
\bottomrule
\end{tabular}
\caption{Observed synthetic alterations.}
\label{tab:alteration-counts}
\end{table}
Missing values also represent a possible outcome of a preceding
editing stage in which observed values identified as erroneous are
blanked before imputation. The experimental setting therefore also
covers the subsequent correction task in such a workflow. It does
not assess the accuracy of the preceding error-identification and
blanking stage.

\subsection{Examples from the synthetic records}
\label{sec:case-records}

Table~\ref{tab:fl525-records} extracts selected fields from the actual
input and reference data. Record 1 has five introduced blanks,
including \code{Q3}, \code{DX2B}, and \code{D22}. Record 2 has a
single introduced blank in \code{Q12}. Record 3 is unchanged. The
table shows only three selected fields; the record-level alteration
count refers to all 71 response fields.
\begin{table}[htbp]
\centering\small
\begin{tabular}{rllrrr}
\toprule
ID & Version & Altered fields & Q3 & Q12 & D22\\
\midrule
1 & Reference & -- & 4 & 3 & 3\\
1 & Input & 5 & -- & 3 & --\\
2 & Reference & -- & 4 & 1 & 2\\
2 & Input & 1 & 4 & -- & 2\\
3 & Reference/input & 0 & 1 & 2 & 2\\
\bottomrule
\end{tabular}
\caption{Selected synthetic response fields.}
\label{tab:fl525-records}
\end{table}
A dash denotes a blank or a nonapplicable alteration count. An
introduced blank may remove either a selected option or a recorded
nonselection. Editing therefore concerns the completeness of the
administered responses as well as the presence of positive selections.

\subsection{Initial validation and the donor partition}
\label{sec:case-partition}

The complete initial checks identify 16,226 admissible records and
13,774 inadmissible records, respectively 54.09\% and 45.91\% of the
input. Table~\ref{tab:initial-partition} reports this common validation
partition, which determines correction eligibility.
\begin{table}[htbp]
\centering\small
\begin{tabular}{lrr}
\toprule
Initial validation & Records & Share (\%)\\
\midrule
Admissible & 16,226 & 54.09\\
Inadmissible & 13,774 & 45.91\\
\addlinespace
Total & 30,000 & 100.00\\
\bottomrule
\end{tabular}
\caption{Initial admissibility of the editing input.}
\label{tab:initial-partition}
\end{table}
The initial partition is verified by the common incompatibility and
Horn checks. Counts of failed requirements and counts of inconsistent
records describe different quantities. The 16,226 initially admissible
records form the fixed donor pool for \pkg{SSPICE}; only the 13,774
inadmissible records are submitted for correction. The same partition
is used by the comparator. Both procedures are evaluated on the same
editing input and definitive validation specification. Neither method
receives the pre-alteration reference or the alteration log as a
correction input; these are retained solely for ex post evaluation.
Final resolution is assessed against the full common specification.

\subsection{Hierarchical SCIA partitions}
\label{sec:scia-partitions}

The hierarchical configuration is necessary for the present case
study. An attempted single run on the complete questionnaire did not
complete implicit-edit derivation and therefore could not proceed to
correction of the full record. The six-partition configuration was
introduced to make derivation and subsequent imputation operational
in SCIA.
\par
Real questionnaires and structured datasets in official statistics
can induce strongly interdependent editing constraints. In such
settings, optimal error localization is NP-hard in general, while the
complete set of implied edits may become prohibitively large. These
computational difficulties are not specific to a particular
implementation. The hierarchical SCIA configuration addresses them
operationally in the present application. The observed need for
partitioning should be understood in this broader computational
context, without implying that partitioning is unavoidable for every
questionnaire or every exact solution method.
\par
SCIA processes six ordered partitions, P01 through P06. Each of the
74 nontechnical model fields belongs to exactly one partition: 71
original responses and three auxiliary variables. The technical marker
\code{END\_INTERVIEW} is fixed throughout, and \code{ID\_RECORD}
is retained as the record key outside the editable model. The
partition membership and rule counts are reported in
Table~\ref{tab:scia-partitions}. Logical-edit predicates are
translated
into incompatibilities rather than introduced as separately editable
logical-outcome fields.
\begin{table}[htbp]
\centering\small
\begin{tabular}{lp{7.1cm}rr}
\toprule
Block & Fields assigned to the block & Fields & Edits\\
\midrule
P01 & D1, VAUX\_AGE, D2, D3A\_HOME, D3A\_OTHER,
D3A\_REF, VAUX\_D3B & 7 & 29\\
P02 & D3B\_1--D3B\_14, D3B\_31--D3B\_42,
D3B\_46, D3B\_998, D3B\_999, VAUX\_NAT & 30 & 266\\
P03 & D3C, D12, Q1--Q6, Q7\_1--Q7\_3, Q8 & 12 & 93\\
P04 & Nine binary response indicators, Q10--Q12, DX1,
D4, DX4, DX2A, DX2B & 17 & 142\\
P05 & D5A--D5E, D13 & 6 & 115\\
P06 & D22, D23 & 2 & 12\\
\midrule
Total & & 74 & 657\\
\bottomrule
\end{tabular}
\caption{SCIA partition membership.}
\label{tab:scia-partitions}
\end{table}
Each incompatibility is assigned to the latest partition containing
one of its fields. Fields belonging to earlier partitions that occur
in that incompatibility are retained as fixed context, with fixity
level 9; fields owned by the current partition have level 0. No rule
is dropped or duplicated. The three AND lists occur in P02 and their
members are included when checking dependencies. Thus the conjunction
of the six rule subsets is the original set of 657 incompatibilities.
The fixed contexts are listed in Table~\ref{tab:scia-contexts}.
\begin{table}[htbp]
\centering\small
\begin{tabular}{llp{7.0cm}}
\toprule
Block & Continuation field & Fixed fields from earlier blocks\\
\midrule
P01 & VAUX\_D3B & None\\
P02 & VAUX\_NAT & VAUX\_AGE, D3A\_HOME, D3A\_REF,
VAUX\_D3B\\
P03 & Q8 & VAUX\_AGE, D3A\_REF, VAUX\_NAT\\
P04 & DX2B & VAUX\_AGE, D3A\_REF, VAUX\_NAT, D3C, Q8\\
P05 & D13 & VAUX\_AGE, D3A\_REF, VAUX\_NAT, D3C, DX2B\\
P06 & END\_INTERVIEW & VAUX\_AGE, D3A\_REF, VAUX\_NAT,
D3C, D13\\
\bottomrule
\end{tabular}
\caption{SCIA interfaces and fixed contexts.}
\label{tab:scia-contexts}
\end{table}
Continuation fields identify the interfaces for interviews that
proceed; early termination remains permitted. At each stage, the
current records are checked against the local specification. Locally
admissible records supply the stage's donors, while locally
inadmissible records are submitted to correction. Donors are therefore
stage-specific, unlike the fixed globally admissible SSPICE pool.
\par
For each partition, SCIA performs rule checking and normalization,
record checking, implicit-edit derivation, and imputation.
Derivation and imputation are performed when local errors and donors
are present. Updated records are merged by identifier before the next
partition. A record must pass the current and preceding requirements
to proceed; unresolved records retain their incoming values and are
flagged. Previous decisions remain fixed in later partitions.
\par
The partitioned domains contain respectively 8, 35, 16, 23, 12, and
8 fields, including fixed contexts and the technical end marker.
Auxiliary definitions are enforced through the translated constraints.
Within their owner partition, the auxiliary fields can enter SCIA's
localization cover; the common retrospective cost nevertheless counts
only original responses. Final validation uses the full global
specification. Preservation of earlier constraints follows from the
rule assignment and fixed contexts, whereas global minimum response
cost does not follow from the sequential decomposition.


\section{Comparative evaluation of SSPICE and SCIA}
\label{sec:application}

The comparison evaluates the \pkg{SSPICE} correction run and
SCIA applied through a hierarchical configuration with six partitions.
Both outputs are assessed against the same input and consistency
specification. The analysis separates success in restoring
consistency, modification cost, the locations and consequences of
changes, and computational effort. All measurements are obtained from
stored outputs; neither correction procedure is rerun for this
comparison.

\subsection{Common protocol and verification}
\label{sec:comparison-protocol}

The input contains 30,000 records and 71 original response fields,
together with the identifier \code{ID\_RECORD} and technical marker
\code{END\_INTERVIEW}. Before comparing outputs, the analysis aligns
records by identifier and verifies equality of all original responses
and the technical marker. Every comparison returns zero differences.
The common initial check identifies 16,226 admissible records and
13,774 inadmissible records. The latter constitute the correction
population and the denominator for correction coverage. The
\pkg{SSPICE} output is the corrected response dataset retaining the
original category and local-code representations. Derived auxiliary
values are recomputed from these responses before validation. Both
corrected datasets are checked using the same incompatibility
specification and its corresponding Horn representation; their
record-level admissibility decisions agree. These checks establish
agreement under the implemented requirements, rather than independent
knowledge of the true responses.
\par
The distinction between original and canonical representations is
particularly important for \code{D12} and \code{DX4}. Their internal
encoding records presence or absence, while the corrected data retain
local text codes. The primary modification count compares original
responses with corrected responses. A second count uses the common
presence/blank projection for these two fields. Comparing text codes
directly with canonical presence indicators would mix representations
and would not measure corrections on a common scale.
\par
For method $m$ and record $i$, the unit-cost intervention measure is
\begin{equation}
C_i^{(m)}=\sum_{j\in\mathcal{R}}
 \mathbf{1}\{y_{ij}^{(m)}\ne x_{ij}\},
\qquad |\mathcal{R}|=71,
\label{eq:hamming}
\end{equation}
where $x_{ij}$ and $y_{ij}^{(m)}$ are the initial and corrected
responses. Comparisons normalize numerical formatting while preserving
blank states and local text codes. Filling, blanking, and replacing a
present value each count once. Identifiers, the interview-end marker,
and derived auxiliary variables are excluded from this cost.
\par
The numerical results below concern admissibility and intervention costs.

\subsection{Correction settings}
\label{sec:run-settings}

The SSPICE driver requires package version 0.1.0 and uses a fixed pool
of 16,226 initially admissible records. The 13,774 inadmissible
records
are processed in one correction call, with six parallel workers,
batches of 100 records, and at most 150 iterations per record. These
batches distribute the workload; they are not questionnaire
partitions.
The search stops early when no violations remain. The driver seed is
20261201, no strata are specified, the imputation method is
\code{donor}, and \code{END\_INTERVIEW} is immutable. Each correction run starts from the common editing input.
\par
Table~\ref{tab:sspice-controls} reports the correction settings,
including the energy weights, change penalties, temperature controls,
and proposal settings.
\begin{table}[htbp]
\centering\small
\begin{tabular}{p{9cm}l}
\toprule
Setting & Value\\
\midrule
Maximum iterations per record & 150\\
Parallel workers; batch size & 6; 100\\
Random seed & 20261201\\
Imputation; strata & Donor; none\\
Reuse of completed batches & No\\
Routing, logical-edit, auxiliary weights & 1, 1, 1\\
Change-distance weight & 2\\
Fill, blank, replacement penalties & 1, 2, 3\\
Local look-ahead weight & 0.5\\
Initial temperature & Automatic\\
Final temperature; cooling fraction & $10^{-4}$; 0.90\\
Candidate modalities per node & 10\\
Nodes explored per iteration & 1\\
Logical repair: evaluations; changed fields & 1,000; 2\\
Logical repair beam width & 10\\
Minimum donors; marginal fallback & 1; enabled\\
Gate-flip filled-share threshold & 0.5\\
Freeze stratum variables & Yes\\
\bottomrule
\end{tabular}
\caption{SSPICE correction controls.}
\label{tab:sspice-controls}
\end{table}
With automatic initialization, the temperature is the maximum of the
final temperature, the floored initial total violation count, and the
change weight times the largest elementary penalty. Under the saved
settings this is $\max\{10^{-4},\lfloor N_0\rfloor,6\}$, where
$N_0$ is the initial total violation count. Temperature decreases
linearly during the cooling fraction of the iteration budget and
remains at its final value thereafter. The local look-ahead term adds
a transition penalty during proposal acceptance, in addition to the
state score in Equation~\ref{eq:sspice-score}. The retained
filling control is saved as 1 but is unused by the proposal
procedure; stratum freezing has no effect
when strata are absent.
\par
SCIA processes the six partitions sequentially.
Its configuration is given in
Table~\ref{tab:scia-controls}. Fields inherited from earlier
partitions and the technical end marker are fixed; current owner
fields remain editable. No additional matching keys or marginal controls are specified. The donor reservoir
is populated from locally admissible records at each stage. The
reservoir capacity is a limit, not the number of available donors.
\begin{table}[htbp]
\centering\small
\begin{tabular}{p{7.3cm}p{5.0cm}}
\toprule
Setting & Configuration examined\\
\midrule
Partition order & P01, P02, P03, P04, P05, P06\\
Current owner fields: fixity & 0\\
Earlier contexts and end marker: fixity & 9\\
Initial imputation mode & 1: restricted joint donor\\
Statistics output & Enabled\\
Donor reservoir capacity & 50,000\\
Maximum donations per donor & 99,999\\
External time limit & 0: no external limit\\
Additional localization weights & None\\
Additional matching keys or conditions & None specified\\
Separate localization stage & Not used\\
Combinatorial localization refinement & Inactive in examined version\\
\bottomrule
\end{tabular}
\caption{SCIA correction settings.}
\label{tab:scia-controls}
\end{table}
All six partitions use imputation mode 1, a donor reservoir capacity
of 50,000, and a maximum of 99,999 donations per donor. SCIA's
localization tie-breaking generator is initialized at 15478327.
No common random seed is imposed across the two methods.

\subsection{Consistency restoration and correction coverage}
\label{sec:restoration}

Both procedures restore admissibility in all 13,774 initially
inconsistent records. No record remains unresolved, and none of the
16,226 initially admissible records becomes inconsistent.
Table~\ref{tab:scia-coverage} summarizes the verified outcomes.
\begin{table}[htbp]
\centering\small
\begin{tabular}{lrr}
\toprule
Measure & SCIA & SSPICE\\
\midrule
Input records & 30,000 & 30,000\\
Initially inadmissible & 13,774 & 13,774\\
Restored to admissibility & 13,774 & 13,774\\
Unresolved records & 0 & 0\\
Regressions & 0 & 0\\
Correction coverage (\%) & 100.00 & 100.00\\
Initially admissible records changed & 0 & 0\\
\bottomrule
\end{tabular}
\caption{Verified consistency restoration.}
\label{tab:scia-coverage}
\end{table}
The intersection of successful corrections is therefore the entire
initially inconsistent population. There are no cases resolved only by
one method, and none unresolved by both. Consequently, the paired cost
comparison is unaffected by differential success in this experiment.
Both methods attain the maximum possible correction coverage on this
input, but this empirical result does not imply guaranteed success on
other inputs or under different restrictions.
\par
Admissibility also does not identify a unique correction. Among the
13,774 corrected records, the complete corrected response vectors agree
for 768 records and differ for 13,006. Across the two outputs, 101,990
response cells have different final values. These are differences
between admissible outputs, not additional inconsistencies or counts
of errors relative to independently known truth.

\subsection{Modification cost and paired outcomes}
\label{sec:modification-cost}

SCIA modifies 72,675 original response cells, compared with 101,943
for \pkg{SSPICE}. All changes occur in initially inconsistent records.
The original-response and presence/blank-projection totals coincide
for each method, confirming that the aggregate cost difference is
preserved under the common structural projection of \code{D12} and
\code{DX4}. Table~\ref{tab:scia-costs} reports the distribution over
the 13,774 records corrected by both procedures.
\begin{table}[htbp]
\centering\small
\begin{tabular}{lrr}
\toprule
Measure & SCIA & SSPICE\\
\midrule
Modified response cells & 72,675 & 101,943\\
Mean per corrected record & 5.28 & 7.40\\
Minimum & 1 & 1\\
First quartile & 2 & 3\\
Median & 3 & 7\\
Third quartile & 5 & 9\\
Maximum & 28 & 31\\
\bottomrule
\end{tabular}
\caption{Modification costs on common successes.}
\label{tab:scia-costs}
\end{table}
The aggregate difference is 29,268 cells: SCIA introduces 28.71\%
fewer modifications relative to the \pkg{SSPICE} total. This
corresponds to approximately 2.12 fewer changes per corrected record
on average under the common unit-cost measure.
\par
Aggregate totals conceal variation across records.
Table~\ref{tab:scia-paired-costs} classifies the paired costs and
reports the total number of changes within each class.
\begin{table}[htbp]
\centering\small
\begin{tabular}{lrrrr}
\toprule
Paired outcome & Records & Share (\%) & SCIA cells & SSPICE cells\\
\midrule
Fewer changes with SCIA & 5,900 & 42.83 & 30,504 & 61,167\\
Equal change counts & 7,207 & 52.32 & 29,875 & 29,875\\
Fewer changes with SSPICE & 667 & 4.84 & 12,296 & 10,901\\
\bottomrule
\end{tabular}
\caption{Paired modification costs.}
\label{tab:scia-paired-costs}
\end{table}
SCIA requires fewer changes in 5,900 records, the methods tie in
7,207, and \pkg{SSPICE} requires fewer changes in 667. Equal counts do
not require equal corrected values. The maximum difference in favor of
SCIA is 26 cells, while that in favor of \pkg{SSPICE} is 14 cells.
\par
The 667 records favoring \pkg{SSPICE} provide lower-cost admissible
alternatives under the common validation requirements. Thus the SCIA
output does not attain the unrestricted full-record unit-cost minimum
for every record. Its hierarchical configuration, localization
options,
and operational restrictions must be distinguished from the exact
Fellegi--Holt optimization target. These results also do not confer an
optimality guarantee on the stochastic procedure.

\subsection{Different admissible paths}
\label{sec:paired-paths}

Two records illustrate why consistency restoration and minimum change
must be assessed separately. In the implemented routing metadata,
\code{D3C} records permanent residency in the interview country, and
category zero leads to \code{END\_INTERVIEW}. Changing this upstream
answer can therefore eliminate requirements for downstream responses,
while retaining category one can require their completion.
Table~\ref{tab:scia-path-examples} shows selected response values.
\begin{table}[htbp]
\centering\small
\begin{tabular}{rlrrr}
\toprule
Record & Field or cost & Input & SCIA & SSPICE\\
\midrule
24,028 & D3C & 1 & 0 & 1\\
       & Q3 & -- & -- & 3\\
       & D5A & 999 & -- & 999\\
       & Changed responses & -- & 5 & 31\\
4,045 & D3C & 1 & 0 & 1\\
      & Q3 & -- & -- & 3\\
      & Changed responses & -- & 24 & 10\\
\bottomrule
\end{tabular}
\caption{Selected admissible correction paths.}
\label{tab:scia-path-examples}
\end{table}
A dash denotes a blank, or a nonapplicable input cost. Change counts
refer to all 71 response fields, not just the displayed items. For
record 24,028, SCIA changes \code{D3C} to zero and returns an
admissible record with five changes. \pkg{SSPICE} retains the recorded
residency answer and returns an admissible completion with 31 changes.
For record 4,045, the same difference in the residency decision
occurs, but blanking the downstream recorded responses yields 24 SCIA
changes, whereas the \pkg{SSPICE} completion requires ten.
\par
The examples establish that the effect of an upstream routing decision
on modification cost depends on the entire observed record. They do
not establish which residency answer is true. In an operational
application, reliability weights or immutability restrictions on
eligibility fields would express information not captured by an
unweighted count. Such restrictions would also change the correction
problem being compared.

\subsection{Computational effort}
\label{sec:comparison-times}

Computations were performed on a laptop equipped with an Intel
Core i5-1145G7 processor at 2.60 GHz, four physical cores, eight
logical threads and 16 GB of RAM, running Windows 11 Pro. 
Table~\ref{tab:scia-times} reports the available timing measurements
with their recorded scopes. SCIA times are sums across the six
partitions. Its imputation phase accounts for 226.68 seconds,
implicit edit derivation for 0.83 seconds, and all recorded processing
phases for 264.65 seconds. The \pkg{SSPICE} report records
5,119.64 seconds for the correction phase and 5,427.30 seconds for the
complete pipeline.
\begin{table}[htbp]
\centering\small
\begin{tabular}{llr}
\toprule
Method & Recorded phase & Seconds\\
\midrule
SCIA & Imputation, sum across partitions & 226.68\\
SCIA & Derivation, sum across partitions & 0.83\\
SCIA & All recorded processing phases & 264.65\\
SSPICE & Correction phase, six workers & 5,119.64\\
SSPICE & Complete reported pipeline & 5,427.30\\
\bottomrule
\end{tabular}
\caption{Recorded computational times.}
\label{tab:scia-times}
\end{table}
The measurements have different boundaries. SCIA's sum of recorded
processing times excludes the surrounding checks and verification; the
\pkg{SSPICE} correction phase includes its internal proposal checking.
The complete \pkg{SSPICE} pipeline additionally includes preparation,
preflight, export, and final verification. The rows overlap within
each method and must not be added together. These observations
describe the measured execution, but do not support a percentage speed
advantage based on matched end-to-end workloads. 
The \pkg{SSPICE} correction time is supplied explicitly to the
comparison script and cross-checked against the original phase report.
It is distinct from the total pipeline time. A controlled runtime
benchmark would require matching the included processing stages and
recording the corresponding SCIA end-to-end time.


\section{Discussion}
\label{sec:discussion}

\subsection{Admissibility and minimum-change objectives}
\label{sec:discussion-objectives}

Equal correction coverage allows intervention costs to be compared
over the entire initially inconsistent population. SCIA's lower
aggregate cost and the record-level alternatives favoring either
method must be interpreted in relation to their operational objectives
and restrictions.
\par
As described in Section~\ref{sec:scia-theory}, the Fellegi--Holt
optimum is distinct from the output of the greedy localization used
in the examined SCIA version. Complete-edit derivation does not itself
solve the localization optimization problem. The hierarchical
configuration further restricts later corrections by retaining
earlier decisions.
\par
\pkg{SSPICE} uses modification penalties to guide stochastic search,
with admissibility prioritized in retaining candidate states. Its
finite iteration budget and stopping at zero violations do not
establish minimum cost among admissible records. Moreover, its
fill, blank, and replacement penalties differ, whereas the empirical
comparison charges one unit for each modified original response.
SCIA's internal localization can also involve auxiliary fields and
fixity priorities excluded from that retrospective response cost.
Consequently, a shared admissibility specification does not imply
identical internal objectives or search restrictions.

\subsection{Formal optimality and ex post certificates}
\label{sec:discussion-certificates}

Optimality is a property of a feasible correction relative to a
specified optimization problem. It can be established by an exact
algorithm, or certified after a candidate has been constructed by a
different procedure. Independent validation of a returned record
establishes membership in the admissible set; minimum-change
certification additionally requires evidence excluding cheaper
admissible alternatives. These statements apply equally to corrections
obtained by stochastic search, greedy localization, or exact methods. 
\par
For an initially inconsistent record $x$, let $U(x)$ be the unit-cost
response modification count of a verified admissible correction.
If $L(x)$ is a valid lower bound for the same problem, then
\begin{equation}
L(x)\leq C^\star(x)\leq U(x).
\label{eq:optimality-bounds}
\end{equation}
Equality of the bounds certifies minimum change, irrespective of how
the correction was generated. With integer unit costs, an equivalent
certificate consists of a verified candidate of cost $U(x)$ and a
proof that the common requirements admit no candidate of cost at most
$U(x)-1$. A search that merely fails to find a cheaper correction
within a time or iteration limit does not provide that proof. 
\par
An elementary certificate is available when an initially inconsistent
record is repaired by changing exactly one original response. If
auxiliary and edit variables are determined by those responses and
technical fields are fixed, a zero-response-change candidate cannot
remove the initial inconsistency. The lower bound is therefore one,
and a verified one-change correction attains it. This argument uses
the original responses as the charged coordinates; independently
changing an auxiliary outcome cannot substitute for repairing its
defining inputs. 
\par
For larger costs, certification requires a stronger lower bound or an
exhaustive exclusion of cheaper candidates. An exact audit may impose
the common full-record constraints and minimize the same response
cost, or test feasibility below the candidate cost. Any bound or
termination status must refer to that model, including its blank
conventions, derived-variable definitions, immutable fields, and cost
accounting. A certificate for a different internal objective does not
automatically certify the comparison criterion.
\par
The present comparison provides verified admissible outputs and their
paired costs, but does not include a systematic independent
minimum-cost audit. For each record, the smaller observed cost is an
upper bound on the common optimum. In the 667 records where
\pkg{SSPICE} changes fewer responses, its admissible output disproves
minimum change of the corresponding SCIA output under the common
full-record criterion. The converse applies to the 5,900 records
favoring SCIA. Neither observation establishes that the cheaper
candidate is itself optimal. The remaining 7,207 cost ties likewise
do not establish optimality or equality of corrected values. 
\par
These comparisons concern the common evaluation problem. A candidate
found by one procedure need not satisfy every operational restriction
imposed internally by the other. The findings therefore distinguish
full-record minimum response cost from optimization within a
restricted correction space, rather than contradicting the formal
Fellegi--Holt principle.

\subsection{Routing decisions and preservation of information}
\label{sec:discussion-information}

Minimum change preserves the largest number of recorded fields, or
the greatest retained weight, among admissible alternatives. This is a
precise intervention criterion, but it does not identify the unknown
true responses or guarantee preservation of distributions,
associations, and subsequent estimates. Equally costly corrections can
modify different variables and lead to different statistical results.
Donor-based replacement introduces empirical information into value
selection without guaranteeing those properties either.
\par
The path examples in Section~\ref{sec:paired-paths} illustrate how
eligibility decisions affect both intervention cost and the information
retained in a record. Reliability weights or immutable eligibility
fields can express substantive priorities, provided they are applied
consistently to both procedures.
\par
Joint hot-deck imputation transfers several values from the same
donor, thereby retaining observed combinations within the donated
block. Preservation of associations with retained recipient fields
also depends on donor matching. In SSPICE, values are proposed from
empirical distributions conditional on predecessor information and,
where specified, strata. This conditioning need not capture all
statistical dependencies, since routing proximity does not imply
statistical sufficiency. Consequently, associations beyond those
represented by the conditioning information may be altered.
Conversely, drawing proposals from different donor contributions,
with less restrictive fallback distributions when needed, reduces
dependence on the availability of a single jointly compatible donor.
This flexibility does not guarantee sufficient empirical support or
successful correction within a finite search budget. The resulting
trade-off between proposal flexibility and preservation of
multivariate associations requires empirical assessment.

\subsection{Computational scope and further evaluation}
\label{sec:discussion-scope}

A controlled runtime comparison would require matching the processing
stages identified in Section~\ref{sec:comparison-times}, with separate
timings for derivation, localization, donor preparation, correction,
and validation.
\par
The empirical conclusions concern one synthetic questionnaire and one
configuration per procedure. Additional questionnaires,
alternative error mechanisms, donor pools, stochastic seeds, and
partition choices would assess robustness beyond this application.
The framework can also address statistical and administrative
registers when their dependencies and consistency requirements admit
the supported representation; this study does not supply empirical
evidence for all such applications. 

\section{Conclusions}
\label{sec:summary}

This study compares graph-based stochastic editing with categorical
Fellegi--Holt editing under a common specification of admissible
records. Both \pkg{SSPICE} and the hierarchical SCIA configuration
restore consistency in every initially inconsistent record of the
FL525 application. SCIA introduces fewer response modifications in
aggregate, while the paired comparison identifies admissible
lower-cost corrections from either method. The results characterize
the examined configurations and do not establish universal
superiority. 
\par
The comparison establishes admissibility and intervention costs;
independent lower bounds would additionally permit minimum-change
certification for either procedure. Such certification and assessment
of statistical information preservation are complementary extensions
of the present evaluation.
\par
A reproducible editing comparison should therefore report the common
requirements, effective operational restrictions, modification
criterion, validation outcomes, and the scope of any optimality
evidence. These elements support informed choices between correction
strategies and separate parsimonious intervention from reconstruction
quality and preservation of statistical information.


\end{document}